%% file: main.tex
\documentclass{pazhb} 

\usepackage[hyperfootnotes=false]{hyperref}
\usepackage[utf8]{inputenc}
\usepackage[T2A]{fontenc}
\usepackage{color}
\usepackage{epsf}
\usepackage{amsmath}
\usepackage{amsfonts}
\usepackage{amssymb}
\usepackage{epsf}
\usepackage{graphicx}
\usepackage{gensymb}
\usepackage{float}
\usepackage{changes}
\usepackage{adjustbox}

\begin{document}

\title{A Semi-Analytical Method for Estimating the Impact of Post-Recombination Accretion on the Merger Rate of Primordial Black Hole Binaries Dynamically Formed in Virialized Dark Matter Halos}

\author{
  A. Konovalov$^{1,2} $\email{konovalov.aa22@physics.msu.ru}
     \addresstext{1}{Faculty of Physics, Lomonosov Moscow State University, Moscow}
     \addresstext{2}{Sternberg Astronomical Institute, Moscow}}

\shortauthor{A. Konovalov}

\shorttitle{A Method for Estimating Accretion Impact on PBH Mergers}


\begin{abstract}
    Primordial black holes (PBHs) could have formed in the early Universe and constitute a significant fraction of cold dark matter (DM). Their masses can grow substantially after the recombination epoch due to baryon accretion, leading to an increase in the PBH fraction in DM and a modification of the mass spectrum. Both parameters affect the formation rate of dynamically captured PBH binaries in virialized DM halos (VDMHs) at redshifts $z \sim 7\text{--}15$. Dynamically formed PBH pairs merge via gravitational-wave emission and thus serve as additional sources for ground- and space-based laser interferometers. The treatment of post-recombination matter accretion onto PBHs is strongly model-dependent. In this work, the relation between the final and initial masses of an accreting PBH is approximated by two time-dependent parameters: the Eddington mass-growth factor and the characteristic mass scale for entering the efficient accretion regime. Simple formulas and their asymptotics are derived for the enhancement factors of the PBH fraction in DM, the merger rates of PBH binaries in VDMHs, and the evolution of merging binary parameters for an arbitrary initial PBH mass spectrum.
    

\end{abstract}

\input{1_intro}
\input{2_acc}
\input{3_merge}
\input{4_asym}
\input{5_conc}

\section*{Acknowledgments}
The author thank Prof. K. Postnov for useful discussions.

The study was conducted under the state assignment of Lomonosov Moscow State University.

\label{lastpage}

\bibliographystyle{pazh}
\bibliography{reflist_rus}

\end{document}

%% file: 1_intro.tex
\section*{Introduction}
\label{sec:intro}

Primordial black holes (PBHs) are a viable candidate for cold dark matter (DM) as well as potential sources of gravitational-wave signals detected by current ground-based interferometers such as LIGO--Virgo--KAGRA \citep{Dokuchaev2026} and anticipated by future space-borne detectors such as LISA, TianQin \citep{2026LRR....29....1L}, and Taiji \citep{2020IJMPA..3550075R}.

The formation of PBH binaries is traditionally divided into two key channels: the early channel, consisting of binaries formed in pairs during the radiation-dominated era in the early Universe, and the late channel, consisting of binaries dynamically captured in virialized dark matter halos (VDMHs)~\citep{2024arXiv240408416R}. During the post-recombination epoch, PBHs have sufficient time to accrete baryonic matter from the surrounding medium, leading to mass growth and, consequently, a significant transformation of both the mass spectrum and the mass fraction of PBHs in cold dark matter. In turn, the PBH fraction is one of the key parameters governing the dynamical formation rate of PBH binaries in the late channel~\citep{2020PhRvD.102d3505D}.

As shown in~\citep{2026arXiv260706737K}, efficient post-recombination accretion can enhance the PBH merger rate in the late channel by several orders of magnitude. However, quantitative estimates of the merger-rate enhancement factors $\mathcal{E}_{R2}$ (the two-body formation channel of PBH binaries in DM halos) and $\mathcal{E}_{R3}$ (the three-body channel) are highly sensitive to the details of the adopted accretion model. Different approaches --- such as the Bondi--Hoyle--Littleton (BHL) and Park--Ricotti (PR) prescriptions \citep{2025JCAP...08..006J}, which account for different physical effects and include different parameters---yield different mass-growth efficiencies. A numerical calculation of the merger rates of PBH binaries formed this way across various astrophysical accretion models, for an arbitrary initial PBH mass spectrum, and while properly accounting for the non-instantaneous infall of single PBHs into VDMHs requires substantial computational resources.

In this work, a universal semi-analytical method is proposed that bypasses computationally expensive numerical integration. Realistic accretion models are shown to be well approximated by two parameters. Using this parameterization, simple factorizable formulas are derived for an arbitrary initial PBH mass spectrum describing the enhancement factors of the PBH mass fraction in DM, the PBH merger rate in VDMHs, and the transformation of integral characteristics of merging systems. The asymptotic expressions obtained will allow rapid estimates of the optimistic enhancement of the late-channel PBH binary merger rate at an arbitrary redshift, which will also help account for the non-instantaneous infall of PBHs into VDMHs.

%% file: 2_acc.tex
\section*{Approximation of Accretion Modeling}
\label{sec:acc}

Following~\citep{2026arXiv260706737K}, the problems of post-recombination accretion onto PBHs (at redshifts from recombination $z_{\mathrm{rec}}$ until their infall into VDMHs at $z_\text{cut-off}$) and their subsequent merger in VDMHs (at an arbitrary $z<z_\text{cut-off}$) are treated separately.

\subsection*{Accretion Regimes}
\label{sec:acc:reg}
In this work, the Bondi--Hoyle--Littleton (BHL) model is used to approximate the accretion outcomes; however, any realistic accretion model is assumed to include a sub-Eddington (inefficient) regime and a transition to an Eddington (efficient) regime, and can therefore be approximated by a method analogous to that presented below in this section.

In the BHL model~\citep{2008ApJ...680..829R}, the accretion rate can be represented by the following expression\footnote{In the literature on accretion processes, mass is more commonly denoted by a capital letter $M$, while a lowercase $m$ denotes the accretion rate normalized to the Eddington luminosity; however, in this work the PBH mass is denoted by a lowercase letter to avoid confusion with the total mass of a binary system.}:
\begin{equation}
\dot{m}_\text{BHL} = 4\pi \lambda \rho_B r_B^2 v_\text{eff},
\end{equation}
where $\rho_B$ is the surrounding gas density, $r_B$ is the Bondi radius, $v_\text{eff}$ is the effective velocity of the PBH relative to the gas, and $\lambda$ is a dimensionless factor accounting for cosmological factors.
The factor $\lambda$ governs the transition from the sub-Eddington to the Eddington regime:
\begin{equation}
\lambda = \exp\left(\frac{9/2}{3+\beta^{3/4}}\right)\,x_\text{cr}^2,
\end{equation}
Here, the main role is played by its second factor, the square of the critical radius,
\begin{equation}
    x_\text{cr} = \frac{r_\text{cr}}{r_B} = \frac{1}{1+\sqrt{1+\beta}},
\end{equation}
where the parameter $\beta \sim m$ characterizes gas viscosity. The square of the critical radius is characterized by the following asymptotics: $x_\text{cr}\Big|_{m\to0}=\frac{1}{2}$ and $x_\text{cr}\Big|_{m\to \infty} = \frac{1}{\sqrt{m}}$. Thus, at low masses the accretion rate $\dot{m}$ is proportional to the mass $m$, whereas at high masses it is proportional to the square of the mass $m^2$.

Only this factor is retained as modifying the scaling of the accretion rate:
\begin{equation}
    \label{sec:acc:reg:eq}
    \dot{m} = k_1(z) \left(1+\sqrt{1+m k_2(z)}\right)^{-2} m^2
\end{equation}
It is also noted that the range of variation of the accretion cut-off redshift $z_\text{cut-off}$, associated with PBH virialization in halos, is much narrower than the considered range of PBH masses $m$. Therefore, during integration the coefficient $k_2(z)$ can be taken as approximately constant, $k_2(z) \sim \mathrm{const} = \frac{p}{B}$, where $B$ is the first approximating parameter, playing the role of the minimum PBH mass in the efficient accretion regime at a given epoch. The numerical value of $p$ is set to $4$ (see details in the subsection below). This allows variables to be separated and Eq.~\eqref{sec:acc:reg:eq} to be integrated:
\begin{equation}
    \label{sec:acc:eq}
    \int k_1(z)\, dz = \log\frac{y\,(m)}{y\,(m_0)} - \left(\frac{1}{y\,(m)}-\frac{1}{y\,(m_0)}\right),
\end{equation}
where $y\,(m) = -1+\sqrt{1+\frac{p\,m}{B}}$.

Consider the asymptotic behavior of the right-hand side in the limit of large initial masses $m_0$: $y(m_0)\Big|_{m_0 \to \infty} = \sqrt{\frac{p\,m_0}{B}}$, and since $\log(y) \gg \frac{1}{\sqrt{y}}$ at large $y$, the right-hand side simplifies to $\frac{1}{2}\log \frac{m}{m_0}$. A second approximating parameter $A$ can now be introduced:
\begin{equation}
    \label{sec:acc:fA}
    A = e^{2\int k_1(z)\, dz} = \frac{m}{m_0}\Big|_{m_0 \to \infty}\,.
\end{equation}
The parameters $A$ and $B$ allow the merger rate of PBH binaries in VDMHs to be estimated while accounting for different regimes of prior accretion.
In this work, the parameter ranges $A\in(10;10^4)$ and $B\in(1;10^3)$ are used for demonstration, describing both relatively gentle and vigorous accretion.

\subsection*{Determination of Parameters $A$ and $B$}
\label{sec:acc:fit}
\begin{figure}[htbp]
	\centering
	\includegraphics[width=1\linewidth]{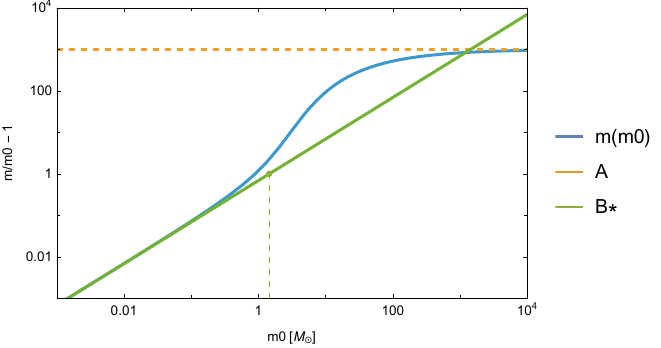}
	\caption{Illustration of the definition of the approximating coefficients for post-recombination accretion onto PBHs. The blue curve is plotted numerically for the given parameters $A = 10^3$ and $B = 10\,M_\odot$. The orange dashed line shows the Eddington plateau at high masses, and the green solid line shows the low-mass asymptotics. \label{sec:acc:fig}}
\end{figure}

The approximating accretion parameters $A$ and $B$ can be obtained by analyzing the dependence $\frac{m}{m_0} - 1\;\left(m_0\right)$ (see the illustrative plot in Fig.~\ref{sec:acc:fig}). Note that this curve is parameterized by the accretion cut-off redshift $z_\text{cut-off}$ (to be discussed in the subsection below).

The parameter $A$ is defined as the level of the Eddington plateau (see Eq.~\eqref{sec:acc:fA}) for the right-hand asymptotics and takes the form $A = \frac{m}{m_0}\Big|_{m_0 \to \infty}$.

The parameter $B$ is computed from the abscissa value at the point $(1,\, B_\star)$ for the left-hand asymptotics, where $B = B_\star \log A$, i.e., at the point of a twofold mass increase. This asymptotics can be obtained by considering the limit $y(m_0)\Big|_{m_0 \to 0} = \frac{p\,m_0}{2 B}$ together with $\log(y) \ll 1/\sqrt{y}$ and has the form $\frac{m}{m_0}-1 = \frac{p\,\log A}{4B}m_0$ (which is why $p=4$ is chosen).

\subsection*{Redshift Dependence of Parameters on $z_\text{cut-off}$}
\label{sec:acc:z}
The parameters $A$ and $B$ depend on the accretion cut-off redshift, so all formulas derived in the sections below correspond to an arbitrary cut-off redshift $z_\text{cut-off}$. The exact form of these dependences is dictated on the adopted accretion model. However, it can be safely stated that $A(z)$ increases as $z_\text{cut-off}$ decreases --- corresponding to PBH mass growth over time --- and $B(z)$ decreases as $z_\text{cut-off}$ decreases --- corresponding to a lowering of the threshold for entering the efficient accretion regime over time.

In the simplest case, $k_1(z)$ and $k_2(z)$ have a polynomial dependence on $z$ (see~\cite{2008ApJ...680..829R}). Thus, on the $A$--$B$ diagram, the curve parameterized by $z_\text{cut-off}$ is an exponential function.

Analyzing the evolution of these accretion parameters is necessary when accounting for the duration (non-instantaneousness) of PBH infall into VDMHs, i.e., time intervals during which some PBHs are still accreting baryonic matter while others are already dynamically forming binaries and merging via gravitational-wave emission. The merger rate at an arbitrary redshift can be written in terms of the parameters $A(z)$ and $B(z)$ as follows:
\begin{equation}
    \mathcal{R}_{L2,3}(z) =\frac{N_\text{VDMH}(z)}{N_\text{PBH}} \mathcal{E}_{L2,3}(A,\,B)\,\mathcal{R}_\text{L2,3\,w/o acc}(z)\,,
\end{equation}
where $N_\text{VDMH}$ is the number of virialized PBHs and $N_\text{PBH}$ is the total number of PBHs (note that in this model the total number of PBHs is assumed constant). Such a factorized representation significantly reduces computational costs.

%% file: 3_merge.tex
\section*{Approximation of PBH Population and Merger Characteristics}
\label{sec:merge}

The main idea for simplifying the integration of expressions is to turn the complicated dependence $m(m_0)$ into a piecewise function $m\,(m_0) = m_0 + (A-1)\,w(m_0 - B)\,m_0$, where in the simplest case $w$ is the Heaviside (step) function. Such an approximation is motivated by the fact that significant mass growth of accreting PBHs is of particular interest, as it strongly affects the PBH binary merger rates.

\subsection*{PBH Fraction in DM}
\label{sec:merge:f}

Following~\citep{2026arXiv260706737K}, in the linear approximation the change in the PBH mass fraction in DM, $f$, is directly proportional to the change in the population-averaged mass $\langle m \rangle_i$:
\begin{equation}
    f = f_i \frac{\langle m \rangle}{\langle m \rangle_i},
\end{equation}
where the subscript ``$i$'' refers to the recombination epoch (the onset of accretion), while an omitted subscript refers to an arbitrary redshift.

The enhancement factor of the PBH fraction in DM is defined as the ratio of the mean mass with post-recombination accretion to that without it, and can be expressed as
\begin{equation}
    \label{sec:merge:f:f}
    \begin{aligned}
    \mathcal{E}_{f} = \frac{\langle m \rangle}{\langle m \rangle_i}& = \frac{1}{\langle m \rangle_i}\int_0^\infty m \psi_i(m_i)\,dm_i \\&= 1+(A-1)\,\alpha_m(B),
    \end{aligned}
\end{equation}
where $\alpha_m (B) = \frac{1}{\langle m \rangle_i} \int w(m_i - B)\,m_i\, \psi_i(m_i)\,dm_i$ is a function of the parameter $B$ incorporating the initial PBH mass spectrum $\psi_i(m_i)$.

It is worth noting that although the integration limits here and below are written from zero to infinity (or omitted), in reality the allowed mass range of the PBH population is determined by the specific formation model~\citep{Dokuchaev2026}. In any case, the high-mass tail of the mass spectrum is expected to be strongly suppressed, which justifies taking the upper limit to infinity.

Here and below, the following initial PBH mass spectra are used to demonstrate the derived approximations: a log-normal spectrum $\psi_{LN}(m) = \frac{1}{m}\sqrt{\frac{\gamma}{\pi}}\exp{\left[-\gamma\left(\log{\frac{m}{\langle m \rangle_i}}+\frac{1}{4\gamma}\right)^2\right]}$ with parameters $\langle m \rangle_i = 20\,M_\odot$ and $\gamma = 1$, and a truncated power-law spectrum $\psi_{PC}(m) = \frac{\langle m \rangle_i}{m_{cut}\left(\langle m \rangle_i-m_{cut}\right)} \left(\frac{m}{m_{cut}}\right)^{-\frac{2\langle m \rangle_i - m_{cut}}{\langle m \rangle_i-m_{cut}}}$ with parameters $\langle m \rangle_i = 20\,M_\odot$ and $m_{cut} = 0.1\,M_\odot$.

\begin{figure}[htbp]
	\centering
	\includegraphics[width=1\linewidth]{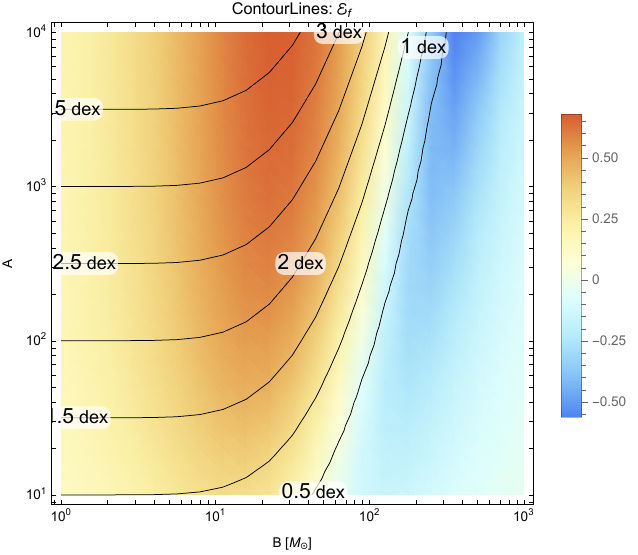}
    \includegraphics[width=1\linewidth]{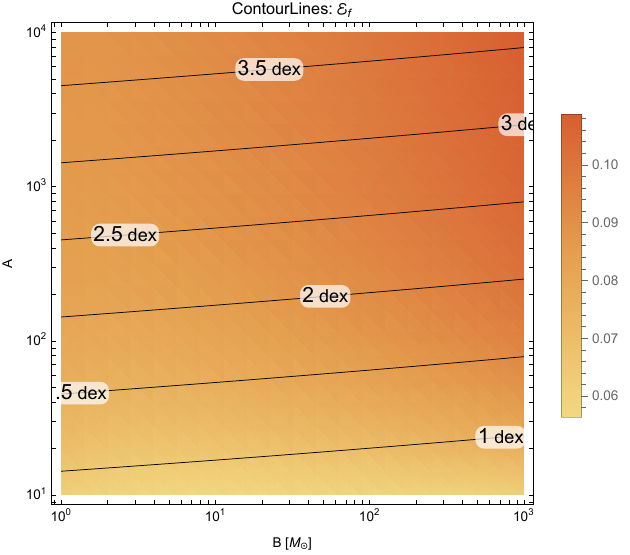}
	\caption{Enhancement factor of the PBH fraction in DM, $\mathcal{E}_f$, due to post-recombination accretion for the demonstrative initial mass spectra: log-normal $\psi_{LN}$ (left) and truncated power-law $\psi_{PC}$ (right). \label{sec:merge:f:fig}}
\end{figure}

In Fig.~\ref{sec:merge:f:fig}, contour lines indicate the values of the enhancement factor of the PBH fraction in DM, $\mathcal{E}_f$, in dex (orders of magnitude), while the color shading shows the relative error in the same units. The error is evaluated with respect to the numerical solution of Eq.~\eqref{sec:acc:eq}.

\subsection*{Transformation of Variables $M$, $\eta$}
\label{sec:merge:tr}
In this work, the formation of PBH binaries in the late channel (from initially unassociating PBHs) is considered within the model of~\citep{2024arXiv240408416R}. Up to constants and functions of the merger redshift of the formed binaries, the differential merger rates in the two-body ($\frac{d \mathcal{R}_{L2}}{dm_1 dm_2}$) and three-body ($\frac{d \mathcal{R}_{L3}}{dm_1 dm_2}$) late channels, respectively, can be written as
\begin{equation}
    \begin{aligned}
        \frac{d \mathcal{R}_{L2}}{dm_1 dm_2} & \propto f_\text{PBH}^2  \eta^{-5/7}\psi(m_1)\psi(m_2)\,, 
    \\[0.5ex]
    \frac{d \mathcal{R}_{L3}}{dm_1 dm_2} & \propto f_\text{PBH}^3\eta^{-1+\frac{\gamma_a}{7}}M^{3-\frac{\gamma_a}{7}}\mathcal{F}\left(\frac{\langle m \rangle}{2 \eta M}\kappa_\text{min}\right)\times\\
    &\quad\quad\times\psi(m_1)\psi(m_2),
    \end{aligned}
\end{equation}
where $k_\text{min} = 5$ is the hardness parameter and $\gamma_a \in (1;\,2)$ is the power-law index, together with the total mass of the system $M = m_1+m_2$ and the symmetric mass ratio $\eta = \frac{m_1m_2}{(m_1+m_2)^2}$ \footnote{The inverse transformation is given by $m_{1,2} = \frac{M}{2}\left(1\pm\sqrt{1-4\eta}\right)$.}. 

The integration domain $(m_1, \, m_2)$ is partitioned into four rectangles with boundaries along the lines $m_{i1,2} = B$. The effect of accretion on the variables $M$ and $\eta$ in these regions is examined below:
\begin{itemize}
    \item $m_{1i} \sim m_{2i} < B$ --- neither the first nor the second PBH undergoes accretion, so $m_1 = m_{1i}$ and $m_2 = m_{2i}$. The total mass is $M = m_1 + m_2 = m_{1i} + m_{2i} = M_i$, and the symmetric mass ratio is $\eta = \eta_i$.
    
    \item $m_{1i} \sim m_{2i} > B$ --- both PBHs accrete, so $m_1 = A\, m_{1i}$ and $m_2 = A\,m_{2i}$. The total mass is $M = m_1 + m_2 = A\,m_{1i} + A \,m_{2i} = A\, M_i$, and the symmetric mass ratio is $\eta = \frac{A\,m_{1i}A\,m_{2i}}{(A\,m_{1i} + A \,m_{2i})^2} = \eta_i$.
    
    \item $m_{1i} > B > m_{2i}$ --- the first PBH undergoes accretion while the second does not, so $m_1 = A\,m_{1i}$ and $m_2 = m_{2i}$. The total mass is $M = m_1 + m_2 = m_{1i} + A \,m_{2i} = \frac{M}{2}\left(A+1+\left(A-1\right)\sqrt{1-4\eta_i}\right) \simeq A\, M_i$, since $\eta_i\ll1$ in this region. The symmetric mass ratio is $\eta =\frac{A\,m_{1i}\,m_{2i}}{(A\,m_{1i} + m_{2i})^2}=\frac{A\,\eta_i}{\left(A+1+\left(A-1\right)\sqrt{1-4\eta_i}\right)^2} \simeq\frac{1}{A}\,\eta_i$. The rectangle $m_{1i} < B < m_{2i}$ is analogous up to swapping $m_1$ and $m_2$.
\end{itemize}

The late-channel merger rates are functions of the total mass and the symmetric mass ratio raised to some powers $m$ and $n$, respectively. Thus, the net effect of accretion in these four regions is expressed as follows:
\begin{itemize}
        \label{sec:acc:tr:f}
        \item $m_{1i} \sim m_{2i} < B$:\\
        $M^m\eta^n = A^0M_i\times A^0\eta_i = 1\times M_i\eta_i$
        \item $m_{1i} \sim m_{2i} > B$:\\
        $M^m\eta^n = A^mM_i\times A^0\eta_i = A^m\times  M_i\eta_i$
        \item $m_{1i} > B > m_{2i}$: \\
        $M^m\eta^n \simeq A^mM_i\times A^{-n}\eta_i = A^{m-n}\times  M_i\eta_i$
\end{itemize}
    
\subsection*{Merger-Rate Enhancement Factors}
\label{sec:merge:enh}
Approximations for the merger-rate enhancement factors are derived below. These factors are defined as the ratio of the merger rate with post-recombination accretion to that without accretion in the limit of small PBH mass fractions\footnote{Throughout the remainder of the text, the limit of small mass fractions is assumed everywhere, though the notation is omitted for readability.}, which eliminates model-dependent prefactors:
\begin{equation}
	\mathcal{E}(z) = \frac{\mathcal{R}_\text{acc}(f_i, z)}{\mathcal{R}_\text{w/o acc}(f_i, z)}\bigg|_{f_i \to 0}
\end{equation}

\begin{figure}[htbp]
	\centering
	\includegraphics[width=1\linewidth]{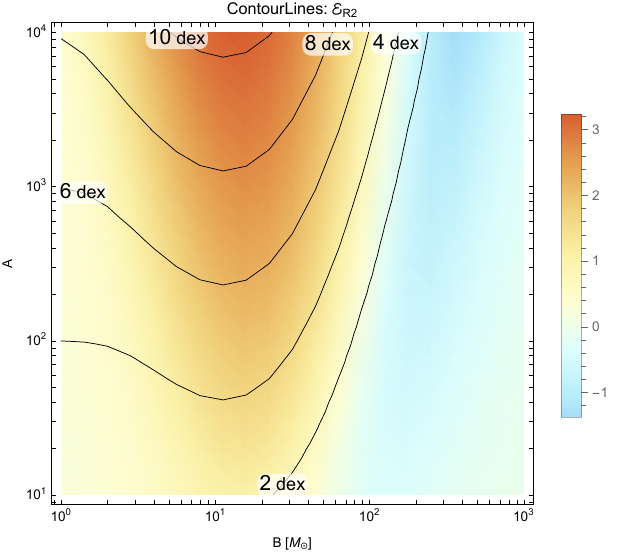}
	\includegraphics[width=1\linewidth]{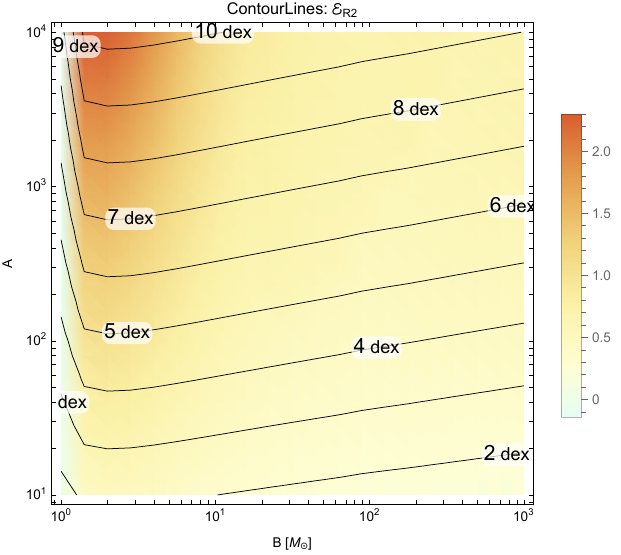}
	\caption{Enhancement factors of PBH mergers in the late two-body channel $\mathcal{E}_{R2}$ due to post-recombination accretion for the demonstrative initial mass spectra: log-normal $\psi_{LN}$ (left) and truncated power-law $\psi_{PC}$ (right). \label{sec:merge:enh:fig2}}
\end{figure}

The enhancement factor $\mathcal{E}_{R2}$ for the two-body channel is approximated by partitioning the integration domain into four rectangles and applying the transformations from~\ref{sec:acc:tr:f}. Accounting for the enhancement of the PBH fraction in DM from~\ref{sec:merge:f:f}, the following expression is obtained (see Fig.~\ref{sec:merge:enh:fig2}):
\begin{equation}
    \begin{aligned}
        \mathcal{E}_{R2} &= \frac{\iint_{(0,\,0)}^{(B,\,B)}\,d\mathcal{R}_\text{L2}+2\iint_{(B,\,0)}^{(\infty,\,B)}\,d\mathcal{R}_\text{L2}+\iint_{(B,\,B)}^{(\infty,\,\infty)}\,d\mathcal{R}_\text{L2}}{\iint_{(0,\,0)}^{(\infty,\,\infty)}\,d\mathcal{R}_\text{L2 i}}\\[0.5em]
    & = \mathcal{E}_f^2\left(\beta_{R2} + A^{\frac{5}{7}}\,\gamma_{R2} + \alpha_{R2}\right),
    \end{aligned}
\end{equation}
where $\alpha_{R2}$, $\beta_{R2}$, and $\gamma_{R2}$ are functions of $B$:
\begin{equation}
    \begin{aligned}
        \alpha_{R2}(B) & = \frac{\iint_{(B,\,B)}^{(\infty,\,\infty)}\,d\mathcal{R}_\text{L2 i}}{\iint_{(0,\,0)}^{(\infty,\,\infty)}\,d\mathcal{R}_\text{L2 i}}\\[0.5em]
    \gamma_{R2}(B) & = \frac{2 \iint_{(B,\,0)}^{(\infty,\,B)}\,d\mathcal{R}_\text{L2 i}}{\iint_{(0,\,0)}^{(\infty,\,\infty)}\,d\mathcal{R}_\text{L2 i}}\\[0.5em]
    \beta_{R2}(B) & = \frac{\iint_{(0,\,0)}^{(B,\,B)}\,d\mathcal{R}_\text{L2 i}}{\iint_{(0,\,0)}^{(\infty,\,\infty)}\,d\mathcal{R}_\text{L2 i}},
    \end{aligned}
\end{equation}
where the factor of $2$ accounts for the equivalence of the integration regions $(B,\,0);(\infty,\,B)$ and $(0,\,B);(B,\,\infty)$ due to the symmetry of the differential merger rates under $m_1\leftrightarrow m_2$, and the coefficients $\alpha,\,\beta,\,\gamma \in (0;\,1)$, while by definition $\alpha+\gamma+\beta = 1$.

Throughout the rest of the text, the coefficients $\alpha,\,\beta,\,\gamma$ refer to the same integration regions, with their subscripts indicating the integrand.

To approximate the merger rate in the three-body channel, the asymptotic behavior of the function $\mathcal{F}\left(\frac{\langle m \rangle}{2 \eta M}\kappa_\text{min}\right)$, entering the differential merger rate and defined as
\begin{equation}
    \begin{aligned}
	\mathcal{F}(\kappa) = \kappa^{-4+\frac{4\gamma_a}{7}} &\Big[\frac{6\sqrt{\pi}}{7-\gamma_a} + \frac{72}{63-8\gamma_a}\kappa^{-\frac{1}{2}}\\
    & + \frac{15\sqrt{\pi}}{70-8\gamma_a}\kappa^{-1} + \frac{22}{77-8\gamma_a}\kappa^{-\frac{3}{2}} \Big],
    \end{aligned}
\end{equation}
needs to be extracted. For values $A\gtrsim10$ considered in this problem, $\kappa \gg 1$ across the entire region, so the asymptotic form $\mathcal{F}(\kappa)~\sim~\frac{6\sqrt{\pi}}{7-\gamma_a} \kappa^{-4+\frac{4\gamma_a}{7}}~\propto~\left(\frac{\langle m \rangle}{\eta M}\right)^{-4+\frac{4\gamma_a}{7}}$ is selected.

\begin{figure}[htbp]
	\centering
	\includegraphics[width=1\linewidth]{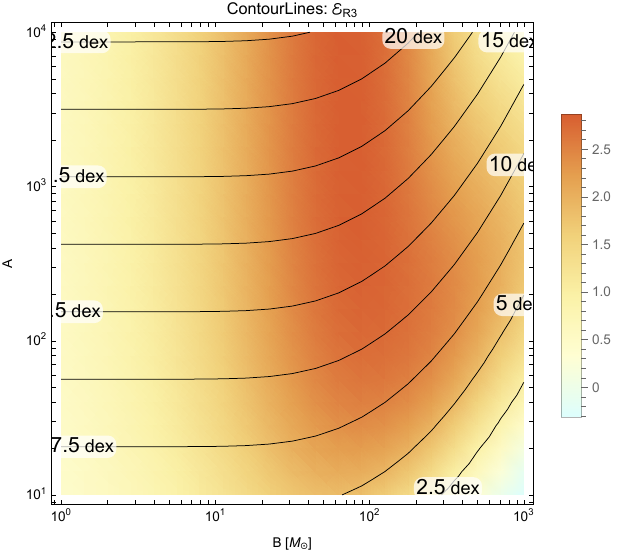}
	\includegraphics[width=1\linewidth]{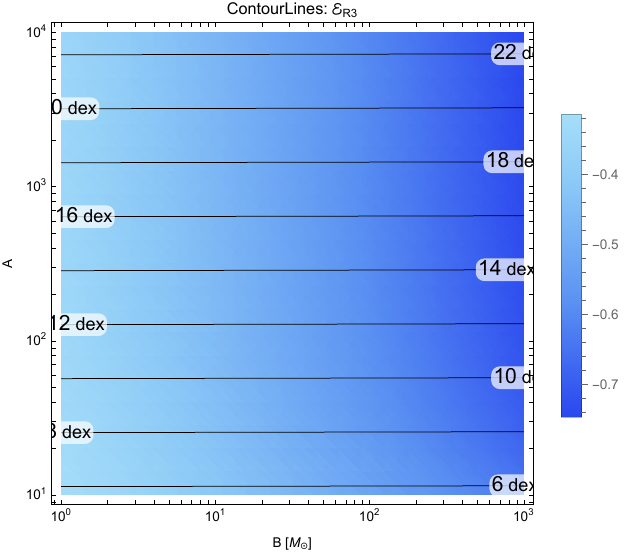}
	\caption{Enhancement factors of PBH mergers in the late three-body channel $\mathcal{E}_{R3}$ due to post-recombination accretion for the demonstrative initial mass spectra: log-normal $\psi_{LN}$ (left) and truncated power-law $\psi_{PC}$ (right). \label{sec:merge:enh:fig3}}
\end{figure}

Partitioning the differential merger rate into rectangles, applying the transformations from~\ref{sec:acc:tr:f}, and accounting for the enhancement of the PBH fraction in DM from~\ref{sec:merge:f:f}, an approximation for the merger-rate enhancement factor in the three-body channel is obtained (see Fig.~\ref{sec:merge:enh:fig3}):
\begin{equation}
    \mathcal{E}_{R3} = \mathcal{E}_f^{-1+\frac{4\gamma_a}{7}}\Big(\beta_{R3} + A^{4-\frac{2\gamma_a}{7}}\,\gamma_{R3} +A^{7-\frac{5\gamma_a}{7}} \, \alpha_{R3}\Big).
\end{equation}

\subsection*{Change in the Character of Mergers}
In addition to the enhancement of PBH binary merger rates, their distributions $\frac{dR}{dM}$ and $\frac{dR}{d\eta}$ are also transformed. Since the latter is not defined near equal masses ($\eta = \frac{1}{4}$), integral characteristics of merging systems are introduced --- namely, system quantities normalized to the merger rate:
\begin{equation}
    \begin{aligned}
        \hat{M} &= \frac{\iint M\,d\mathcal{R}(f_i, z)}{\iint d\mathcal{R}(f_i, z)}\bigg|_{f_i \to 0}
        \\[0.5em]
        \hat{\eta}&=\frac{\iint \eta\,d\mathcal{R}(f_i, z)}{\iint d\mathcal{R}(f_i, z)}\bigg|_{f_i \to 0}
    \end{aligned}
\end{equation}

These characteristics can be expressed in terms of their counterparts without post-recombination accretion:
\begin{equation}
    \begin{aligned}
        \hat{M} &= \hat{M_i}\,\frac{\mathcal{E}_{MR}}{\mathcal{E}_{R}}
        \\[0.5em]
        \hat{\eta}&=\hat{\eta_i}\,\frac{\mathcal{E}_{\eta R}}{\mathcal{E}_{R}}
    \end{aligned}
\end{equation}
where the factors $\mathcal{E}_{MR}~=~\frac{\iint M\,d\mathcal{R}(f_i, z)}{\iint M_i d\mathcal{R}_i(f_i, z)}$ and $\mathcal{E}_{\eta R}~=~\frac{\iint \eta\,d\mathcal{R}(f_i, z)}{\iint \eta_i d\mathcal{R}_i(f_i, z)}$ are defined.

Carrying out transformations analogous to those in the previous subsection, approximations for the integral characteristics are obtained for the two-body channel:
\begin{equation}
    \begin{aligned}
        \hat{M} &= \hat{M_i}\,\frac{\beta_{MR2} + A^{\frac{12}{7}}\,\gamma_{MR2} + A \, \alpha_{MR2}}{\beta_{R2} + A^{\frac{5}{7}}\,\gamma_{R2} + \alpha_{R2}}
        \\[0.5em]
        \hat{\eta}&=\hat{\eta_i}\,\frac{\beta_{\eta R2} + A^{\frac{12}{7}}\,\gamma_{\eta R2} +\alpha_{\eta R2}}{\beta_{R2} + A^{\frac{5}{7}}\,\gamma_{R2} + \alpha_{R2}}
    \end{aligned}
\end{equation}
and for the three-body channel:
\begin{equation}
    \begin{aligned}
        \hat{M} &= \hat{M_i}\frac{\beta_{MR3} + A^{5-\frac{2\gamma_a}{7}}\,\gamma_{MR3} +  A^{8-\frac{5\gamma_a}{7}} \, \alpha_{MR3}}{\beta_{R3} + A^{4-\frac{2\gamma_a}{7}}\,\gamma_{R3} +  A^{7-\frac{5\gamma_a}{7}} \, \alpha_{R3}}
        \\[0.5em]
        \hat{\eta}&=\hat{\eta_i}\frac{\beta_{\eta R3} + A^{5-\frac{2\gamma_a}{7}}\,\gamma_{\eta R3} +  A^{7-\frac{5\gamma_a}{7}} \, \alpha_{\eta R3}}{\beta_{R3} + A^{4-\frac{2\gamma_a}{7}}\,\gamma_{R3} +  A^{7-\frac{5\gamma_a}{7}} \, \alpha_{R3}}
    \end{aligned}
\end{equation}

%% file: 4_asym.tex
\section*{Asymptotics of the Approximations}
\label{sec:asym}

In this section, the asymptotic limits of the expressions derived in the previous section are examined. These limits are governed by the relation between the parameter $B$ and the position of the ``peak'' of the distribution (as referred to below). Strictly speaking, this refers to the peak of the integrand functions; moreover, such a peak may not exist at all (e.g., for a power-law distribution). For a simple estimate, the parameter $B$ is compared with the mean mass $\langle m \rangle_i$ of the initial distribution.

\subsection*{Inefficient Accretion Limit}
\label{sec:asym:neg}

Inefficient accretion corresponds to the case where the parameter $B$ lies well to the right of the ``peak'' of the initial mass distribution ($B \sim \infty$). This regime is trivial, as practically no efficient post-recombination accretion onto PBHs occurs.

Consequently, the coefficients $\alpha_m,\,\alpha_{R2,3},\,\gamma_{R2,3} \to 0$ vanish due to an empty integration domain, while the coefficient $\beta_{R2,3} \to 1$ approaches unity. Thus, the enhancement factors approach unity:
\begin{equation}
    \begin{aligned}
        \mathcal{E}_{f} & \to 1,\\
        \mathcal{E}_{R2,3} & \to 1.
    \end{aligned}
\end{equation}

The coefficients $\alpha_{M,\eta \,R2,3},\,\gamma_{M,\eta \, R2,3} \to 0$ vanish in the same way, while $\beta_{M,\eta \, R2,3} \to 1$ approaches unity. Therefore, the integral characteristics also remain unchanged:
\begin{equation}
    \begin{aligned}
        \hat{M}_{2,3} &\to \hat{M}_{2,3\,i},\\
        \hat{\eta}_{2,3}& \to \hat{\eta}_{2,3\,i}
    \end{aligned}
\end{equation}

\subsection*{Efficient Accretion Limit}
\label{sec:asym:eff}
In this regime, the parameter $B$ lies well to the left of the ``peak'' of the initial mass distribution ($B \sim 0$). Here, efficient post-recombination accretion takes place across practically the entire PBH population.

Thus, the coefficients $\beta_{R2,3},\,\gamma_{R2,3} \to 0$ vanish as their integration domains shrink to zero, while the coefficients $\alpha_m,\,\alpha_{R2,3} \to 1$ approach unity. Consequently, the merger-rate enhancement factors have the limits:
\begin{equation}
    \begin{aligned}
        \mathcal{E}_{f} & \to A,\\
        \mathcal{E}_{R2} & \to A^2,\\
        \mathcal{E}_{R3} &\to A^{6-\frac{\gamma_a}{7}}.
    \end{aligned}
\end{equation}
It can be seen that efficient accretion can enhance the merger rate by orders of magnitude.

The coefficients $\beta_{M,\eta \,R2,3},\,\gamma_{M,\eta \, R2,3} \to 0$ vanish analogously, while $\alpha_{M,\eta \, R2,3} \to 1$ approaches unity. Thus, the integral characteristics transform as follows:
\begin{equation}
    \begin{aligned}
        \hat{M}_{2,3} &\to A\, \hat{M}_{2,3\,i},\\
        \hat{\eta}_{2,3}& \to \hat{\eta}_{2,3\,i}.
    \end{aligned}
\end{equation}
Accretion is found to shift the predominantly merging systems toward higher masses.

\subsection*{Intermediate Regime}
In this regime, the parameter $B$ is comparable to the position of the ``peak'' of the initial mass distribution; in other words, efficient post-recombination accretion occurs for only part of the distribution.

In this limit, the coefficients $\alpha_m,\,\alpha_{R2,3},\,\beta_{R2,3},\,\gamma_{R2,3}$ take arbitrary values in the interval $(0;\,1)$. However, the leading term associated with $\gamma_{R2,3}$ can be isolated, since it modifies not only the total mass of the system, as in the previous case, but also the symmetric mass ratio (see~\ref{sec:merge:tr}):
\begin{equation}
    \begin{aligned}
        \mathcal{E}_{R2} & \sim A^{2+\frac{5}{7}},\\
        \mathcal{E}_{R3} & \sim A^{3+\frac{2\gamma_a}{7}}.
    \end{aligned}
\end{equation}

In a similar manner, retaining the leading terms associated with $\gamma_{M,\eta \, R2,3}$, the asymptotic transformations of the integral characteristics are obtained:
\begin{equation}
    \begin{aligned}
        \hat{M}_{2,3} &\sim A\, \hat{M}_{2,3\,i},\\
        \hat{\eta}_{2,3}& \sim \frac{1}{A} \hat{\eta}_{2,3\,i}.
    \end{aligned}
\end{equation}
It is noted that post-recombination accretion in general not only shifts the predominantly merging systems toward higher masses, but also increases the mergers of systems with strongly asymmetric masses.

\subsection*{Monochromatic Mass Function}
A monochromatic initial mass spectrum has the form $\psi_{M}(m) = \delta(m-M)$, where $M$ is the mass of each PBH in the population. In this case, the effect of accretion reduces to comparing the parameter $B$ with the mass scale $M$:
\begin{itemize}
    \item $B>M$ --- accretion does not alter the PBH masses, which corresponds to the inefficient accretion limit (see Sect.~\ref{sec:asym:neg}).
    \item $B\le M$ --- accretion increases the mass of each PBH by the same factor $A$, which corresponds to the efficient accretion limit (see Sect.~\ref{sec:asym:eff}).
\end{itemize}

%% file: 5_conc.tex
\section*{Conclusions}
\label{sec:conc}
In this work, a universal semi-analytical approach (see Sect.~\ref{sec:acc}) is proposed to account for the impact of post-recombination baryon accretion on the merger rates of primordial black holes (PBHs) in the late channel (within virialized dark matter halos). The outcome of the complex, model-dependent accretion process is approximated by two time-dependent parameters: the Eddington mass-growth factor $A$ and the mass scale $B$ at which the efficient accretion regime sets in.

Simple factorizable expressions (see Sect.~\ref{sec:merge}) are derived for the enhancement factors of the PBH fraction in dark matter $\mathcal{E}_f$ as well as for the merger-rate enhancement factors in the two-body $\mathcal{E}_{R2}$ and three-body $\mathcal{E}_{R3}$ channels for an arbitrary initial PBH mass spectrum $\psi_i(m_i)$. Formulas are also obtained for the transformation of the integral characteristics of merging systems: the mean total mass $\hat{M}$ and the symmetric mass ratio $\hat{\eta}$. 

The accuracy of the approximations is demonstrated using log-normal and truncated power-law initial PBH mass spectra. The error of the method is shown to be localized in the parameter $B$ near the peak of the initial distribution and to become negligible elsewhere, or throughout the entire parameter space for a peakless distribution.

Analytical asymptotics (see Sect.~\ref{sec:asym}) are found across three accretion regimes: inefficient, efficient, and intermediate. Efficient accretion across the entire population is shown to lead to an order-of-magnitude increase in the PBH fraction in DM ($\mathcal{E}_f\propto A$) and in the merger rates ($\mathcal{E}_{R2} \propto A^2$, $\mathcal{E}_{R3} \propto A^{6 - \gamma_a/7}$), as well as to shift the characteristic masses of merging systems toward heavier objects ($\hat{M} \to A\hat{M}_i$).

An important effect of the intermediate accretion regime ($B \sim \langle m \rangle_i$) is identified: not only does the fraction of mergers of heavy systems grow substantially, but so does that of systems with pronounced mass asymmetry between the components.

The obtained results confirm the numerical calculations presented earlier in~\citep{2026arXiv260706737K} and enable rapid estimates of late-channel PBH binary merger rates without the need for computationally demanding numerical integration of the accretion history. This provides a convenient analytical tool for constraining early-Universe PBH parameters from future space-based gravitational-wave laser-interferometer observations of merging binary black hole populations.